\documentclass[twocolumn,nofootinbib,floatfix,superscriptaddress]{revtex4}        
\usepackage{graphicx}
\usepackage{booktabs}
\usepackage{epsfig}
\usepackage{bm}
\usepackage[T1]{fontenc}
\usepackage[latin9]{inputenc}
\usepackage{amssymb}
\usepackage{float}
\usepackage{amsmath}
\usepackage{dcolumn}
\usepackage{cancel}
\usepackage[colorlinks]{hyperref}
\usepackage[usenames,dvipsnames]{color}
\allowdisplaybreaks[1]
\newcommand{\A}{\mathcal A}
\newcommand{\Lg}{\mathcal L_{\rm g}}
\newcommand{\dd}{\mathrm d}
\newcommand{\OO}{\mathcal O}
\newcommand{\Ed}{E_d}
\newcommand{\Tr}{T^{\mathrm{eff}}}

\hypersetup{
	breaklinks=true,
	pdfstartview={FitH},    
	colorlinks=true,       
	linkcolor=blue,          
	citecolor=red,        
	filecolor=magenta,      
	urlcolor=blue,           
	anchorcolor=green,      
	linktocpage=true
}

\newcommand{\be}{\begin{equation}}
\newcommand{\ee}{\end{equation}}

\begin{document}

\title{Perturbative black holes with nonlinear visible and hidden gauge interactions}
\author{Hao Chen}
\email{haochen1249@yeah.net}
\affiliation{School of Physics and Electronic Science, Zunyi Normal University, Zunyi 563006,People's Republic of China}
\affiliation{Lanzhou Center for Theoretical Physics, Key Laboratory of Theoretical Physics of Gansu Province, Key Laboratory of Quantum Theory and Applications of MoE, Lanzhou University, Lanzhou 730000,  People's Republic of China}
\author{Hassan Hassanabadi}
\affiliation{Physics Department, California State University, Fresno, CA 93740, USA}
\author{Meng-Yao Zhang}
\affiliation{College of Big Date and Intelligent Engineering, Guizhou University of Commerce, Guiyang, 550014, China}
\author{Qihong huang}
\affiliation{School of Physics and Electronic Science, Zunyi Normal University, Zunyi 563006,People's Republic of China}
\author{Zheng-Wen Long}
\affiliation{College of Physics, Guizhou University, Guiyang 550025, Guizhou, People's Republic of China}

\begin{abstract}
We consider Einstein gravity coupled to visible and hidden Abelian gauge fields with kinetic mixing and a quartic cross interaction. For a dyonic visible field and an electrically charged hidden field, we construct a static spherical black hole branch as a weak-coupling deformation of the Reissner--Nordstr\"om geometry. The leading nonlinear correction falls as the inverse sixth power of the areal radius and is controlled by the difference between the squared magnetic and electric charge amplitudes. A recurrence determines the metric expansion through sixth order in the nonlinear coupling.We derive horizon shifts, energy-condition criteria, thermodynamic quantities, and neutral timelike circular and eccentric orbit dynamics. The fixed-charge first law is verified directly and also follows from the unexpanded radial equations. A characteristic calculation separates two unmodified gauge modes from two mixed modes. An exact root-bracketing identity and an unexpanded numerical check confirm a mode outside the background light cone, even when both optical metrics remain Lorentzian. This excess is a limitation of the isolated cross interaction, rather than an artifact of the weak-coupling solution. The geometric and thermodynamic results therefore describe a formal classical model whose causal completion requires additional input.
\end{abstract}

\maketitle

\section{Introduction}
Black holes provide a setting in which additional gauge sectors can affect spacetime geometry, horizon mechanics, and the motion of test particles. Kinetic mixing between two Abelian fields provides a standard portal between visible and hidden sectors~\cite{Holdom1986}. In gravitational systems, an additional gauge field can contribute to the spacetime geometry and interact with ordinary electromagnetism, even in an exterior region without local charge currents. Such a gauge sector should be distinguished from a prescribed fluid or a distribution of particle dark matter, since its existence alone does not imply a particular halo density profile or identify the particles responsible for cosmological dark matter. Quadratic models involving an ordinary Maxwell field and an additional massless gauge field have been investigated in the context of charged compact stars~\cite{Kiczek2019}, and their source-free black-hole exteriors exhibit a Reissner--Nordstr\"om-type structure with an effective charge incorporating kinetic mixing. The corresponding black-hole thermodynamics has been studied through physical-process and equilibrium-state first laws~\cite{RogatkoWojnar2018}, while Hamiltonian mass variations and staticity conditions have been analyzed under specified boundary assumptions~\cite{RogatkoMass2020}. Further developments include stationary axisymmetric solutions with a cosmological constant and their uniqueness properties in the zero-cosmological-constant limit~\cite{RogatkoStationary2024}, as well as static spherically symmetric black holes in Einstein gravity coupled to a hidden $U(1)$ vector field, including kinetically mixed Einstein--Maxwell--Proca configurations~\cite{OvgunPantig2026}. These studies establish the gravitational and thermodynamic foundations of quadratic two-field models, but their extensions to nonlinear interactions between the gauge sectors remain to be explored.

Magnetic configurations and particle dynamics provide complementary perspectives on the physical implications of hidden gauge fields. Within the kinetic-mixing framework, black holes embedded in visible--hidden Melvin-type magnetic universes have been constructed~\cite{RogatkoMagnetic2023}, while charge--monopole configurations have been investigated in connection with the angular momentum carried by separated electric charges and magnetic poles~\cite{RogatkoMonopole2026}. The motion of charged and magnetized particles, as well as particle collisions, has also been studied in these backgrounds~\cite{RogatkoVermaOrbits2025}, together with synchrotron radiation and particle energy loss around weakly magnetized black holes~\cite{RogatkoVermaRadiation2025}. These investigations demonstrate that additional gauge sectors can influence particle dynamics through both spacetime geometry and direct electromagnetic interactions. In the broader context of nonlinear electromagnetic (NLED) gravity, the motion of neutral and charged test particles has been extensively investigated, including effective potentials, circular orbits, and the innermost stable circular orbit (ISCO)~\cite{Vrba2019,Rayimbaev2020,Vrba2020,hh1,hh2}. Related studies have examined circular orbits and accretion flows around charged black holes coupled to nonlinear electromagnetic fields~\cite{Rehman2024,Sucu2025}. Together, these results provide useful insights into the geometric and dynamical effects of additional gauge interactions \cite{YouYang2026}. Nevertheless, the magnetic configurations and particle couplings considered in some of these works differ from the present setting, where the visible electric and magnetic charges belong to a common spherically symmetric background, the hidden field is purely electric, and the massive test particles carry neither visible nor hidden charge. Their motion therefore probes the gravitational effects of the modified geometry without additional Lorentz-force or magnetic-moment contributions.

Nonlinear electromagnetic theories offer a natural framework for extending the quadratic gauge-field description. Beginning with the Born modification of Maxwell electrodynamics~\cite{Born1933} and its subsequent Born--Infeld formulation~\cite{BornInfeld1934}, nonlinear gauge interactions have been developed in various forms, including the Euler--Heisenberg effective action~\cite{HeisenbergEuler1936,Schwinger1951} and more general theories incorporating electromagnetic duality and conformal invariance~\cite{Bandos2020}. Comprehensive discussions of their theoretical foundations and applications can be found in Ref.~\cite{Sorokin2022}. In the gravitational context, exact Born--Infeld black-hole solutions have been constructed in asymptotically (A)dS spacetimes~\cite{Dey2004,Cai2004}, with their thermodynamic properties subsequently investigated in both canonical and grand canonical ensembles~\cite{Fernando2006,Liang2020}. Extended-phase-space analyses have further revealed nontrivial critical behavior and clarified the contributions of nonlinear electromagnetic parameters to the first law and Smarr relation~\cite{Gunasekaran2012,Kumar2022}. Similarly, static spherically symmetric Einstein--Euler--Heisenberg black holes have been obtained for electric, magnetic, and dyonic configurations~\cite{YajimaTamaki2001}, followed by investigations of their AdS generalizations and thermodynamic properties~\cite{MagosBreton2020}, rotating extensions~\cite{Amaro2024}, and asymptotically flat solutions in string-inspired Euler--Heisenberg theory coupled to a dilaton~\cite{Bakopoulos2024}. Recent studies of dyonic black holes in nonlinear electrodynamics have further demonstrated the possibility of additional turning points and intricate thermodynamic phase structures~\cite{Croney2025}. Beyond thermodynamics, the influence of nonlinear electromagnetic interactions on particle motion has been examined through circular-orbit \cite{Vrba2019,Rayimbaev2020} and accretion-flow analyses~\cite{Rehman2024,Sucu2025}, as well as investigations of black-hole shadows and other optical signatures~\cite{OkyayOvgun2022,Walia2024}. Nonlinear electromagnetic interactions have also motivated the construction of regular black-hole geometries, including the Ay\'on-Beato--Garc\'ia solutions~\cite{ABG1998,ABG1999}, magnetic configurations studied by Bronnikov~\cite{Bronnikov2001}, and related regular solutions~\cite{Burinskii2002}. Collectively, these developments demonstrate that nonlinear gauge interactions can substantially modify black-hole geometry, thermodynamic behavior, and the dynamics of test particles, providing an important theoretical basis for exploring nonlinear extensions of two-field gravitational systems.

Motivated by these developments, we consider a quartic interaction constructed from the product of the quadratic electromagnetic invariants of the visible and hidden gauge fields. Although quartic gauge interactions have a natural low-energy motivation in effective electromagnetic theories, particularly those associated with Euler--Heisenberg-type corrections~\cite{Preucil2017}, the specific cross interaction considered here represents a phenomenological extension of the quadratic two-field framework rather than an interaction already incorporated in the previously studied hidden-gauge black-hole solutions. It introduces a nonlinear length scale and modifies the radial distribution of gauge-field energy while leaving Einstein gravity and the minimal coupling of matter unchanged. An important issue in analyzing such models is the distinction between spacetime geometry and gauge-field propagation. The spacetime metric determines the horizon structure and the geodesic motion of neutral massive particles, whereas electromagnetic perturbations in nonlinear electrodynamics generally propagate along effective optical geometries~\cite{Novello2000}. The characteristic structure of nonlinear electromagnetic theories was systematically investigated by Boillat~\cite{Boillat1970}, with subsequent developments establishing effective geometries for photon propagation~\cite{NovelloSalim2001} and clarifying the Fresnel equation and birefringence properties of nonlinear electromagnetic fields~\cite{ObukhovRubilar2002}. Necessary and sufficient conditions for causal optical metrics in the Pleba\'nski class have also been derived~\cite{Schellstede2016}, while the relationships among energy conditions, characteristic propagation, and causality have received renewed attention~\cite{RussoTownsend2024,RussoTownsend2026}. In particular, effective optical metrics and photon trajectories around ModMax black holes have been investigated~\cite{GuzmanBreton2024}, and comparisons among Born--Infeld, Euler--Heisenberg, and ModMax theories have further illustrated the dependence of electromagnetic propagation on the nonlinear gauge-field model~\cite{GuzmanMontielBreton2024}. The connection between effective null geodesics and eikonal quasinormal modes~\cite{BretonLopez2016}, as well as perturbative gravitational and electromagnetic modes in nonlinear-electromagnetic black-hole backgrounds~\cite{NomuraYoshida2022}, has also been explored. These results emphasize that physically acceptable nonlinear electromagnetic models require a separate examination of their characteristic structures. For the present two-field action, a direct principal-symbol calculation reveals a mixed characteristic outside the background light cone on a regular charged branch. Solving the same quartic action without expanding in its coupling does not eliminate this mode. This limitation must therefore be taken into account when interpreting the geometric and thermodynamic properties of the solutions.

In this work, we construct the asymptotically flat, static, spherically symmetric black-hole branch continuously connected to the quadratic Reissner--Nordstr\"om solution and investigate the effects of the quartic interaction on its geometric, thermodynamic, and dynamical properties. We derive the leading nonlinear correction and analyze the resulting horizon structure and energy conditions, together with the consistency of the black-hole first law. We further investigate the motion of neutral massive test particles, focusing on circular and eccentric timelike orbits, the ISCO, marginally bound orbits, and the separatrix. These analyses provide a systematic assessment of how nonlinear interactions between visible and hidden gauge fields modify black-hole geometry and the associated orbital dynamics. We emphasize that the present weak-coupling analysis does not establish the existence of a regular black-hole center, a microscopic causal completion, or the stability of the fully coupled Einstein--gauge system.

\section{Gauge model and radial field equations}
\label{sec:model}

We use signature $(-,+,+,+)$ and units $G=c=1$. With the standard Einstein--Hilbert normalization, the action is
\begin{equation}
 I=\frac{1}{16\pi}\int\dd^4x\,\sqrt{-g}\,[R+\Lg],
 \Lg=-\frac{X}{4}-\frac{Y}{4}-\frac{\alpha Z}{4}+\lambda XY.
 \label{eq:action}
\end{equation}
In Eq.~\eqref{eq:action}, $R=g^{\mu\nu}R_{\mu\nu}$ is the Ricci scalar of the metric, where $R_{\mu\nu}=R^\rho{}_{\mu\rho\nu}$ is formed from its Levi--Civita connection. Its explicit radial expression for the metric used below is given in Eq.~\eqref{eq:Ricci}. The field strengths are $F_{\mu\nu}=2\nabla_{[\mu}A_{\nu]}$ and $B_{\mu\nu}=2\nabla_{[\mu}B_{\nu]}$, while $X=F_{\mu\nu}F^{\mu\nu}$, $Y=B_{\mu\nu}B^{\mu\nu}$, and $Z=F_{\mu\nu}B^{\mu\nu}$. The kinetic-mixing parameter $\alpha$ is dimensionless; in this normalization $[\lambda]={\rm length}^2$. We define $a=\alpha/2$ and $\kappa=1-a^2$. Positive quadratic gauge kinetic energy requires $|\alpha|<2$, or $\kappa>0$.

The visible potential $A_\mu$ describes ordinary electromagnetism. The additional massless potential $B_\mu$ is an independent Abelian gauge field associated with a possible hidden sector \cite{Holdom1986}. The word ``hidden'' specifies the sector to which the field belongs, rather than its position relative to the horizon: a hidden field can extend into the exterior. The kinetic-mixing and quartic terms couple the two fields, whose field energy and interaction energy both gravitate. Introducing $B_\mu$ does not by itself specify a population of dark-matter particles or a particle-density profile.

The term $\lambda XY$ is a gauge-invariant, parity-even quartic cross interaction: it contains two visible and two hidden field strengths and describes a nonlinear portal between the sectors. It differs from the quadratic portal $\alpha Z$, because the response of either gauge field now depends on the invariant of the other field, even when $\alpha=0$. A possible low-energy origin is an Euler--Heisenberg-type effective action obtained by integrating out heavy particles carrying both gauge charges \cite{HeisenbergEuler1936,Schwinger1951}. The one-loop quartic-field construction is standard; applying it to a charge-weighted combination of the two field strengths generates mixed operators, generally together with visible and hidden self-interactions and other mixed invariants. We do not perform such a microscopic matching here. Keeping $XY$ alone is therefore a specified phenomenological truncation, not a complete low-energy theory guaranteed to satisfy causal constraints ~\cite{Schellstede2016,RussoTownsend2024,RussoTownsend2026}.

In canonical four-dimensional quantum-field normalization this is a dimension-eight operator; the length dimension of $\lambda$ quoted above instead follows from the geometric normalization of Eq.~\eqref{eq:action}. For weak fields it is suppressed relative to the Maxwell terms~\cite{Sorokin2022}. Its effect grows where both sectors have appreciable background fields: the quartic source scales as $r^{-8}$ on a Coulomb background and produces the $r^{-6}$ metric correction derived below. The interaction remains minimally coupled to gravity, contains no explicit curvature, and leaves the potential equations second order. Its modification of gauge characteristics must nevertheless be tested independently of the small geometric correction~\cite{ObukhovRubilar2002,Schellstede2016,RussoTownsend2024}.

Variation of the visible potential gives the source-free equation
\begin{equation}
 \nabla_\mu\big[(1-4\lambda Y)F^{\mu\nu}+aB^{\mu\nu}\big]=0.
 \label{eq:gaugeF}
\end{equation}
The hidden field obeys the corresponding equation
\begin{equation}
 \nabla_\mu\big[(1-4\lambda X)B^{\mu\nu}+aF^{\mu\nu}\big]=0.
 \label{eq:gaugeB}
\end{equation}
Both field strengths also satisfy their Bianchi identities. The Einstein equations take the form $G_{\mu\nu}=\Tr{}_{\mu\nu}$, where
\begin{equation}
\begin{split}
 \Tr{}_{\mu\nu}={}&\left(\frac12-2\lambda Y\right)F_{\mu\gamma}F_\nu{}^\gamma
 +\left(\frac12-2\lambda X\right)B_{\mu\gamma}B_\nu{}^\gamma\\
 &+\frac{\alpha}{4}\left(F_{\mu\gamma}B_\nu{}^\gamma+B_{\mu\gamma}F_\nu{}^\gamma\right)
 +\frac12g_{\mu\nu}\Lg.
\end{split}
\label{eq:stress}
\end{equation}
This tensor is manifestly symmetric. Throughout the paper, $\Tr{}_{\mu\nu}$ denotes the Einstein-source tensor in $G_{\mu\nu}=\Tr{}_{\mu\nu}$, and the density and pressures below use this same normalization. At $\lambda=0$, the visible contribution is precisely $F_{\mu\gamma}F_\nu{}^\gamma/2-g_{\mu\nu}X/8$, as in the normalization of Ref.~\cite{Kiczek2019}.

In a local orthonormal frame, the visible Maxwell contribution has energy density $(\boldsymbol E^2+\boldsymbol B^2)/4$, energy flux $\boldsymbol E\mathbin\times\boldsymbol B/2$, and spatial stresses $-(E_iE_j+B_iB_j)/2+\delta_{ij}(\boldsymbol E^2+\boldsymbol B^2)/4$. This identifies explicitly the electric and magnetic content of the quadratic stress tensor.

For the static spherical branch, we write
\begin{equation}
 \dd s^2=-f(r)\dd t^2+\frac{\dd r^2}{f(r)}+r^2\dd\Omega^2,
 \label{eq:metric}
\end{equation}
with time normalized by $f(\infty)=1$ and $\dd\Omega^2=\dd\theta^2+\sin^2\theta\,\dd\phi^2$. The Ricci scalar defined after Eq.~\eqref{eq:action} is explicitly
\begin{equation}
 R(r)=-f''(r)-\frac{4f'(r)}{r}+\frac{2[1-f(r)]}{r^2}.
 \label{eq:Ricci}
\end{equation}
The radial field strengths are taken as $F=E(r)\,\dd r\wedge\dd t+P\sin\theta\,\dd\theta\wedge\dd\phi$ and $B=\Ed(r)\,\dd r\wedge\dd t$. Thus the visible magnetic field is $b(r)=P/r^2$. We explicitly specialize to zero hidden magnetic charge, $P_d=0$; this is a choice of charge sector, not a property required by a hidden $U(1)$ field. The invariants reduce to $X=2(b^2-E^2)$, $Y=-2\Ed^2$, and $Z=-2E\Ed$. In this configuration the added interaction is $\lambda XY=4\lambda(E^2-b^2)\Ed^2$.

To integrate the gauge equations, use $\nabla_\mu H^{\mu\nu}=(-g)^{-1/2}\partial_\mu[\sqrt{-g}\,H^{\mu\nu}]$ for an antisymmetric tensor. Here $\sqrt{-g}=r^2\sin\theta$, $F^{rt}=-E$, and $B^{rt}=-\Ed$. The temporal components of Eqs.~\eqref{eq:gaugeF} and~\eqref{eq:gaugeB} therefore give $\partial_r\{r^2[(1-4\lambda Y)E+a\Ed]\}=0$ and $\partial_r\{r^2[(1-4\lambda X)\Ed+aE]\}=0$, respectively. Each bracket times $r^2$ is a conserved radial electric displacement flux. Substituting $Y=-2\Ed^2$ gives the integrated visible equation
\begin{equation}
 r^2\big[E+a\Ed+8\lambda E\Ed^2\big]=q_F.
 \label{eq:fluxF}
\end{equation}
Likewise, $X=2(b^2-E^2)$ gives the integrated hidden equation
\begin{equation}
 r^2\big[\Ed+aE+8\lambda(E^2-b^2)\Ed\big]=q_B.
 \label{eq:fluxB}
\end{equation}
We parameterize the asymptotic fields by $E\sim Q/r^2$ and $\Ed\sim Q_d/r^2$. The conserved flux constants are consequently $q_F=Q+aQ_d$ and $q_B=Q_d+aQ$. The amplitudes $Q,Q_d$ should be distinguished from the mixed flux constants and from any convention-dependent normalization of Noether charges \cite{Rasheed1997}. At fixed $\alpha$, fixing the amplitudes fixes the fluxes as well.

The nonzero flux constants are charge data of the black hole solution, fixed by boundary conditions. They do not require nonzero local charge currents in the exterior, just as the exterior electric field of an RN black hole does not require an external charged fluid~\cite{Lundgren2008,Pugliese2011}. Matter carrying ordinary or hidden gauge charge could supply these charges during collapse or accretion, but that process and the interior material configuration are not modeled here. The present calculation therefore assumes charged black hole boundary data without assigning a material source distribution outside the horizon.

Equations~\eqref{eq:fluxF} and~\eqref{eq:fluxB} define the Coulomb branch implicitly. It is the branch approaching the quadratic solution continuously as $\lambda\to0$. Its first-order visible field is
\begin{equation}
 E(r)=\frac{Q}{r^2}
 -\frac{8\lambda}{\kappa r^6}\big[QQ_d^2-a(Q^2-P^2)Q_d\big]
 +\OO(\lambda^2).
 \label{eq:Eexp}
\end{equation}
The hidden electric field is
\begin{equation}
 \Ed(r)=\frac{Q_d}{r^2}
 -\frac{8\lambda}{\kappa r^6}\big[(Q^2-P^2)Q_d-aQQ_d^2\big]
 +\OO(\lambda^2).
 \label{eq:Edexp}
\end{equation}
The magnetic field $b=P/r^2$ follows exactly from the Bianchi identity. To explain the perturbative control condition, insert $E=Q/r^2+\lambda E_1+\cdots$ and $\Ed=Q_d/r^2+\lambda E_{d1}+\cdots$ into the two flux equations. Their linear system has coefficient matrix $\left(\begin{smallmatrix}1&a\\a&1\end{smallmatrix}\right)$, whose inverse is $\kappa^{-1}\left(\begin{smallmatrix}1&-a\\-a&1\end{smallmatrix}\right)$. The nonlinear forcing contains $8\lambda$ times quadratic charge combinations divided by $r^4$ relative to the leading fields. This motivates the conservative practical diagnostic
\begin{equation}
 \epsilon_h=\frac{8|\lambda|(Q^2+P^2+Q_d^2)}{\kappa r_h^4}\ll1.
 \label{eq:smallness}
\end{equation}
This is an estimate of the expansion parameter, rather than an additional field equation or a sharp necessary-and-sufficient bound. It is dimensionless because $[Q]=[P]=[Q_d]={\rm length}$ and $[\lambda]={\rm length}^2$. On the exterior Coulomb continuation the radial factor decreases as $r^{-4}$, so the horizon is the most restrictive location. The factor $1/\kappa$ accounts for amplification near a degenerate quadratic kinetic matrix. Small $\epsilon_h$ controls the field expansion; it does not impose subluminal propagation. A cancellation of the leading metric correction alone does not guarantee weak nonlinear effects, and the constitutive and characteristic matrices must also remain nondegenerate~\cite{Boillat1970,Novello2000}.
\section{Perturbative geometry and horizons}
\label{sec:geometry}
For the radial fields, the Einstein-source tensor is diagonal: $\Tr{}^\mu{}_{\nu}=\operatorname{diag}(-\rho,p_r,p_t,p_t)$. Define $\Sigma=E^2+\Ed^2+\alpha E\Ed+b^2$. Evaluation of Eq.~\eqref{eq:stress} gives the exact density
\begin{equation}
 \rho=\frac{\Sigma}{4}+2\lambda\Ed^2(3E^2-b^2).
 \label{eq:rhoexact}
\end{equation}
The radial pressure satisfies $p_r=-\rho$, whereas the tangential pressure is
\begin{equation}
 p_t=\frac{\Sigma}{4}+2\lambda\Ed^2(E^2+b^2).
 \label{eq:ptexact}
\end{equation}
The relation $p_r=-\rho$ makes a constant lapse prefactor consistent: starting from $g_{tt}=-e^{2\delta(r)}f(r)$, the difference of the temporal and radial Einstein equations gives $\delta'=0$ in the exterior. Asymptotic normalization then gives Eq.~\eqref{eq:metric}.

The temporal Einstein equation becomes
\begin{equation}
 \frac{rf'+f-1}{r^2}=-\rho.
 \label{eq:Einsteintt}
\end{equation}
The angular equation is $f''/2+f'/r=p_t$. It is consistent with the gauge equations and stress conservation. With $f=1-2m(r)/r$, Eq.~\eqref{eq:Einsteintt} implies $m'=r^2\rho/2$. Fixing the ADM mass by $m(\infty)=M$ yields
\begin{equation}
 f(r)=1-\frac{2M}{r}+\frac1r\int_r^\infty x^2\rho(x)\,\dd x.
 \label{eq:integral}
\end{equation}
The fields inside this integral must solve the nonlinear flux equations. Replacing them by their Coulomb values without their first-order corrections would give an inconsistent coefficient.

Define the effective quadratic charge parameter
\begin{equation}
 \A=\frac{Q^2+P^2+Q_d^2+\alpha QQ_d}{4}.
 \label{eq:Adef}
\end{equation}
Substitution of Eqs.~\eqref{eq:Eexp} and~\eqref{eq:Edexp} into the density gives $\rho=\A/r^4+2\lambda Q_d^2(P^2-Q^2)/r^8+\OO(\lambda^2)$. Performing the integral therefore gives
\begin{equation}
 f(r)=1-\frac{2M}{r}+\frac{\A}{r^2}
 +\frac{\lambda c_6}{r^6}+\OO(\lambda^2),
c_6=\frac25Q_d^2(P^2-Q^2).
 \label{eq:lapse}
\end{equation}
We use $\beta=\lambda c_6$ below. The coefficient is determined by the action, the branch, and the charge conventions; it is not a new independent hair parameter. The omitted terms are higher orders in the nonlinear coupling. Appendix~\ref{app:series} gives a recurrence through sixth order.

As a curvature check, tracing Eq.~\eqref{eq:stress} gives $\Tr{}^\mu{}_{\mu}=-2\lambda XY$, so Einstein's equations require $R=2\lambda XY$. Equation~\eqref{eq:Ricci} evaluated on the lapse above gives $R=-20\beta/r^8+\OO(\lambda^2)=8\lambda Q_d^2(Q^2-P^2)/r^8+\OO(\lambda^2)$, in agreement with the field invariants. The quadratic RN geometry instead has $R=0$.

The limits provide useful checks. The quadratic theory is recovered when $\lambda=0$, including the magnetic contribution to $\A$. The Coulomb branch has an exactly vanishing hidden electric field when $Q_d=0$, so the quartic background interaction then vanishes. If $P^2=Q^2$ with $Q_d\ne0$, the leading geometric correction cancels, but the gauge fields, higher-order geometry, and optical cones need not remain unchanged ~\cite{ObukhovRubilar2002,Schellstede2016,RussoTownsend2024}.

The outer spacetime horizon is the largest admissible root of $f(r_h)=0$. For a nonextremal quadratic seed, write $r_\pm^{(0)}=M\pm\sqrt{M^2-\A}$. The perturbative outer radius is
\begin{equation}
 r_h=r_+^{(0)}-
 \frac{\beta}{[r_+^{(0)}]^4(r_+^{(0)}-r_-^{(0)})}
 +\OO(\lambda^2).
 \label{eq:horizonshift}
\end{equation}
This expansion is not uniform close to extremality because the denominator vanishes there. Extremality must instead be obtained from the double-root conditions $f(r_e)=f'(r_e)=0$. These conditions concern the horizon and apply to singular as well as regular black hole geometries. For $\A>0$ and a controlled expansion near the degenerate root, they give
\begin{equation}
 r_e=\sqrt{\A}+\frac{5\beta}{2\A^{5/2}}+\OO(\lambda^2).
 \label{eq:extremalradius}
\end{equation}
The associated extremal mass is
\begin{equation}
 M_e=\sqrt{\A}+\frac{\beta}{2\A^{5/2}}+\OO(\lambda^2).
 \label{eq:extremalmass}
\end{equation}
Equation~\eqref{eq:lapse} is an exterior expansion and cannot be extrapolated reliably to $r=0$. In particular, an inverse-sixth-power term in a truncated lapse does not establish either the presence or removal of a core singularity in the complete nonlinear solution.
\section{Energy conditions and exterior matter interpretation}
\label{sec:energy}

The energy conditions can be evaluated directly on the exact algebraic branch before expanding the metric. Since $\Sigma=(E+a\Ed)^2+\kappa\Ed^2+b^2$, it is nonnegative for $\kappa>0$. The radial null-energy combination vanishes identically, $\rho+p_r=0$. The remaining null-energy combination is
\begin{equation}
 \rho+p_t=\frac{\Sigma}{2}+8\lambda E^2\Ed^2.
 \label{eq:NEC}
\end{equation}
The difference relevant to the dominant energy condition is
\begin{equation}
 \rho-p_t=4\lambda\Ed^2(E^2-b^2).
 \label{eq:DEC}
\end{equation}
The strong condition also requires $\rho+p_r+2p_t=2p_t\ge0$. Thus, on a smooth radial branch, the pointwise conditions $\lambda\ge0$, $\kappa>0$, and $E^2\ge b^2$ are sufficient for all four standard energy conditions. For $\lambda\ge0$ and $\kappa>0$, the null and strong conditions follow even without electric dominance. The latter is needed to guarantee the dominant condition. These statements concern the exact fields, not just their leading charge amplitudes.

For a first-order exterior diagnostic, the source components simplify to
\begin{equation}
 \rho=\frac{\A}{r^4}+\frac{5\beta}{r^8}+\OO(\lambda^2).
 \label{eq:rhopert}
\end{equation}
Stress conservation gives $p_t=-\rho-r\rho'/2$, and hence $p_t=\A/r^4+15\beta/r^8+\OO(\lambda^2)$. With $\A>0$, sufficient first-order conditions throughout $r\ge r_h$ are
\begin{equation}
 \beta\le0,\qquad \A r_h^4+15\beta\ge0.
 \label{eq:ECbound}
\end{equation}
The strongest radial bound in this set comes from the strong condition. This is a perturbative exterior criterion; near saturation, or when the leading correction cancels, higher orders or the exact fields are needed. For example, $Q^2>P^2$ with positive $\lambda$ gives $\beta<0$, but asymptotic electric dominance must still persist along the exterior field solution.

The black hole is the only compact object included in the model; there is no additional star, companion, prescribed material fluid, or particle dark-matter halo. Its exterior nevertheless has a nonzero stress tensor because the visible and hidden gauge fields carry energy and stresses there. This energy decays towards infinity and is already included in the single ADM mass $M$. The exterior is therefore source-free in the charge-current sense, but it is not a vacuum of the Einstein equations. The interior material distribution has not been determined, so the exterior solution does not establish that all matter is confined inside the horizon. A particle halo would require an additional matter action or distribution function \cite{RogatkoWojnar2018}; its rest-mass density cannot simply be identified with the gauge-field energy density $\rho$  \cite{Kiczek2019,RogatkoMass2020}. Satisfaction of energy conditions also does not resolve the gauge-characteristic issue studied next.
\section{Gauge characteristics and optical propagation}
\label{sec:optics}

Nonlinear electrodynamics can make high-frequency gauge perturbations propagate on characteristic cones different from the spacetime null cone~\cite{Novello2000}. Here the visible and hidden perturbations are coupled, so the propagating eigenmodes cannot generally be assigned one metric per gauge field. The principal-symbol calculation in Appendix~\ref{app:principal} gives two physical gauge modes on the ordinary spacetime cone and two mixed modes with modified angular propagation.

Up to a regular conformal factor, the mixed optical metrics can be written as
\begin{equation}
 \dd s_{{\rm opt},\pm}^{2}
 =-f\dd t^{2}+\frac{\dd r^{2}}{f}
 +\frac{r^{2}}{\Gamma_\pm(r)}\dd\Omega^{2}.
 \label{eq:optmetric}
\end{equation}
On the Coulomb branch their first-order angular factors are
\begin{equation}
 \Gamma_\pm(r)=1+
 \frac{16\lambda}{\kappa r^4}
 \left[aQQ_d\pm |Q_d|\sqrt{Q^2+P^2}\right]
 +\OO(\lambda^2).
 \label{eq:Gammas}
\end{equation}
The ordinary modes have $\Gamma_0=1$. In a local spacetime orthonormal frame the dispersion relation is $\omega^2=k_{\hat r}^2+\Gamma_\pm k_\perp^2$. A positive finite $\Gamma_\pm$ gives a Lorentzian optical metric in the static exterior, but does not ensure that its cone lies inside the background cone \cite{Schellstede2016,RussoTownsend2024}. Differentiating this local dispersion relation gives the ray, or group, speed
\begin{equation}
 v_{\rm ray}^2=
 \frac{k_{\hat r}^{\,2}+\Gamma_\pm^{\,2}k_\perp^2}
 {k_{\hat r}^{\,2}+\Gamma_\pm k_\perp^2}.
 \label{eq:raySpeed}
\end{equation}
For purely tangential propagation, the ray and phase speeds coincide: $v_\perp/c=\sqrt{\Gamma_\pm}$, with $c=1$. Purely radial propagation has unit speed. Thus a tangential entry greater than one in Table~\ref{tab:optics} is already a total local speed greater than the background value; it is not a coordinate speed or a sum of separately chosen radial and angular speeds.

For positive $\lambda$ and generic nonzero visible and hidden fields, $\Gamma_+>1$ and $\Gamma_-<1$ at leading order. Indeed, the product of the two bracketed shifts is
\begin{equation}
 (aQQ_d)^2-Q_d^2(Q^2+P^2)
 =-Q_d^2(\kappa Q^2+P^2)<0.
 \label{eq:oppositesigns}
\end{equation}
Changing the sign of $\lambda$ exchanges the fast and slow perturbative branches. This issue is not removed by avoiding the coupling expansion. Let $\mathcal P(\Gamma)$ denote the exact quadratic on the left of Eq.~\eqref{eq:Gammaexact}, with the coefficients defined in Appendix~\ref{app:principal}. On a regular branch with $A_eC_e>0$, $D_e>0$, and $A_eC_e-(a+\chi)^2>0$, its leading coefficient and $\mathcal P(0)=D_e^2$ are positive, whereas
\begin{equation}
 \mathcal P(1)=-D_e\chi^2-A_eC_e\zeta_m^2<0
 \label{eq:exactConeBracket}
\end{equation}
whenever the mixed background coupling is nonzero. Hence the exact roots obey $0<\Gamma_{\rm slow}<1<\Gamma_{\rm fast}$. This proves that a background-relative fast mode persists in the unexpanded quartic theory, independently of truncation errors in the metric or electric fields. The stated regularity inequalities hold for the numerical exterior benchmark.
\begin{table}[htbp]
\centering
\caption{Optical benchmark for Eq.~\eqref{eq:benchmark}. Ring radii and impact parameters retain first-order corrections. The last two columns compare the strictly first-order local tangential speed with the unexpanded characteristic speed at $r=3M$, using the exact nonlinear electric fields. The RN values are $r_{\rm ph}/M=2.695826$ and $b_c/M=4.806867$. The plus mode exceeds the background speed $c$ in both calculations; this benchmark fails the requirement that all gauge cones lie inside the spacetime cone.}
\label{tab:optics}

\renewcommand{\arraystretch}{1.15}
\setlength{\tabcolsep}{3pt}
\scriptsize

\resizebox{\columnwidth}{!}{
\begin{tabular}{|l|c|c|c|c|}
\hline
Mode
& $r_{\mathrm{ph}}/M$
& $b_c/M$
& $\left(v_{\perp}/c\right)_{O(\lambda)}$
& $\left(v_{\perp}/c\right)_{\mathrm{unexp}}$ \\
\hline
Ordinary & 2.696018 & 4.806988 & 1.0000000 & 1.0000000 \\
\hline
Plus & 2.675364 & 4.781019 & 1.0035227 & 1.0035099 \\
\hline
Minus & 2.713162 & 4.828544 & 0.9970758 & 0.9971101 \\
\hline
\end{tabular}
}
\end{table}
Table~\ref{tab:optics} makes the approximation check explicit. At $r=3M$, solving the nonlinear flux equations and the exact characteristic quadratic gives $v_{\perp,\rm fast}/c=1.0035099$ and $v_{\perp,\rm slow}/c=0.9971101$, compared with the strict first-order values $1.0035227$ and $0.9970758$. Reducing $\lambda$ by factors of two reduces the discrepancy at second order, while the fast-mode excess itself remains first order. A finite-coupling resummation consequently changes the numbers slightly but does not restore subluminality.

The isolated cross interaction therefore fails the requirement that every gauge characteristic lie inside or on the background cone. The benchmark is not presented as an acceptable photon theory under that requirement, even though energy conditions and Lorentzian optical metrics can hold. A fast characteristic does not by itself construct a closed causal curve. If the action is interpreted only as a low-energy truncation, these characteristics also do not determine the ultimate front speed of a microscopic theory; omitted operators and its high-frequency completion must then be specified \cite{Sorokin2022}. This truncation of the action is distinct from the expansion of solutions in $\lambda$. The single-field results of Ref.~\cite{RussoTownsend2024} motivate separating energy and causal criteria; the conclusion above instead follows directly from the two-field principal symbol.
\begin{figure}[h]
\begin{center}
\includegraphics[width=0.4\textwidth]{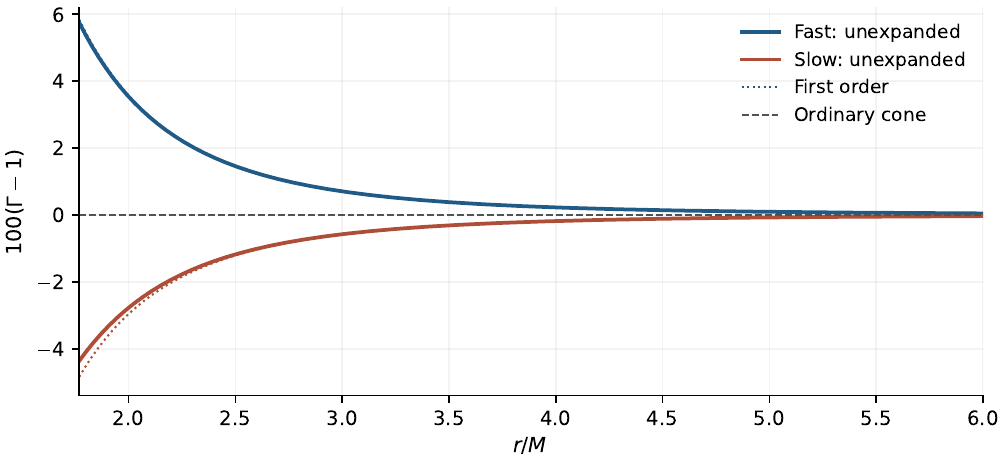}
\caption{Angular-cone shifts for the benchmark of Eq.~\eqref{eq:benchmark}. Solid curves use the unexpanded nonlinear fields and characteristic roots; dotted curves show their first-order approximations. The ordinary modes lie on the horizontal dashed line. The fast cone remains outside the background cone in both calculations, despite both modified metrics being Lorentzian. The radial characteristic sectors coincide with that of the spacetime metric. The plotted interval starts at the first-order background horizon radius.}
\label{fig:cones}	
\end{center}
\end{figure}
For each optical mode, an unstable circular light ray is located at a maximum of $U_\pm=f\Gamma_\pm/r^2$. Its critical impact parameter, normalized at infinity, is
\begin{equation}
 \left.\frac{\dd}{\dd r}\left(\frac{f\Gamma_\pm}{r^2}\right)\right|_{r_{\rm ph,\pm}}=0,
 b_{c,\pm}=\frac{r_{\rm ph,\pm}}
 {\sqrt{f(r_{\rm ph,\pm})\Gamma_\pm(r_{\rm ph,\pm})}}.
 \label{eq:optorbits}
\end{equation}
These are mode-dependent optical quantities. Their appearance in an observed image depends on excitation, mode conversion, and detector coupling to the visible field; a unique observable shadow is not determined here. Provided the optical factors and conformal normalization remain regular and positive at $r_h$, their radial characteristic horizons coincide with the background Killing horizon. The black hole horizon radius and physical area are nevertheless obtained from the spacetime metric, not by using an optical angular area.
\section{Black hole thermodynamics}
\label{sec:thermo}

We now also set $\hbar=k_B=1$ and keep $Q,P,Q_d,\alpha,\lambda$ fixed in thermodynamic derivatives. The horizon equation expresses the ADM mass as
\begin{equation}
 M(r_h)=\frac{r_h}{2}+\frac{\A}{2r_h}+\frac{\beta}{2r_h^5}+\OO(\lambda^2).
 \label{eq:massh}
\end{equation}
The Hawking temperature follows from the surface gravity of the spacetime metric~\cite{Hawking1975}:
\begin{equation}
 T_H=\frac{f'(r_h)}{4\pi}
 =\frac{1}{4\pi r_h}\left(1-\frac{\A}{r_h^2}-\frac{5\beta}{r_h^6}\right)
 +\OO(\lambda^2).
 \label{eq:temperature}
\end{equation}
The matter interaction has no explicit curvature dependence, so the Wald entropy remains the Einstein area entropy~\cite{Wald1993},
\begin{equation}
 S=\frac{A_H}{4}=\pi r_h^2.
 \label{eq:entropy}
\end{equation}
There is no explicit nonlinear entropy correction at fixed areal radius. At fixed mass and charges the horizon shifts, and so does the entropy. The first law is valid for this family when the quantities held fixed are specified; nonlinear electrodynamics does not by itself invalidate black hole mechanics~\cite{Rasheed1997}. In particular, at fixed $Q,P,Q_d,\alpha,\lambda$, Eqs.~\eqref{eq:massh}--\eqref{eq:entropy} give
\begin{equation}
 \left(\frac{\partial M}{\partial r_h}\right)_{\rm ch}
 =\frac12-\frac{\A}{2r_h^2}-\frac{5\beta}{2r_h^6}
 =T_H\frac{\dd S}{\dd r_h}+\OO(\lambda^2).
 \label{eq:firstlawcheck}
\end{equation}
Thus $\dd M=T_H\dd S$ holds to the retained order along the fixed-charge, fixed-coupling horizon family. The exact radial equations give the same result without a coupling expansion: Eq.~\eqref{eq:integral} evaluated at the horizon gives $M=r_h/2+\frac12\int_{r_h}^{\infty}x^2\rho(x)\,\dd x$. The algebraic fields at fixed fluxes have no explicit dependence on $M$, so differentiation of the lower endpoint and the horizon Einstein equation yield
\begin{equation}
 \left(\frac{\partial M}{\partial r_h}\right)_{q_F,q_B,P,\alpha,\lambda}
 =\frac{1-r_h^2\rho(r_h)}{2}
 =2\pi r_h T_H
 =T_H\frac{\dd S}{\dd r_h}.
 \label{eq:firstlawexact}
\end{equation}
This is an identity on a smooth stationary branch of the specified action. It does not establish that the fast gauge mode found in Sec.~\ref{sec:optics} satisfies a causal admissibility criterion.

If the charge amplitudes vary, their work terms must be restored. At fixed $\alpha$ and $\lambda$, the first law through the displayed order is
\begin{equation}
 \dd M=T_H\dd S+\Psi_Q\dd Q+\Psi_P\dd P+\Psi_d\dd Q_d
 +\OO(\lambda^2).
 \label{eq:firstlawcharges}
\end{equation}
The conjugates in this amplitude convention are $\Psi_I=(\partial_I\A)/(2r_h)+(\partial_I\beta)/(2r_h^5)+\OO(\lambda^2)$ for $I=Q,P,Q_d$, with $r_h$ and the other parameters fixed in each derivative. For example, $\Psi_Q=(2Q+\alpha Q_d)/(8r_h)-2\lambda QQ_d^2/(5r_h^5)+\OO(\lambda^2)$. These conjugates account for mixing and are not separately the unmixed electric potentials. At fixed $\alpha$, changing to the conserved-flux basis gives an equivalent first law.

\begin{table}[htbp]
\centering
\caption{Illustrative thermodynamic quantities at fixed mass and charge amplitudes. Entries retain corrections linear in $\lambda$. The units are $M=1$ and $G=\hbar=c=k_B=1$.}
\label{tab:thermo}

\renewcommand{\arraystretch}{1.05}
\setlength{\tabcolsep}{3pt}
\fontsize{5}{6}\selectfont

\begin{tabular*}{\columnwidth}{@{\extracolsep{\fill}}|c|c|c|}
\hline
Quantity & RN limit & Nonlinear branch \\
\hline
$r_h/M$ & 1.768115 & 1.768517 \\
\hline
$MT_H$ & 0.0391044 & 0.0391427 \\
\hline
$S/M^2$ & 9.821339 & 9.825814 \\
\hline
$F_H/M$ & 0.615943 & 0.615391 \\
\hline
$C_{\rm ch}/M^2$ & -28.13690 & -27.85401 \\
\hline
\end{tabular*}

\end{table}

The RN and nonlinear columns of Table~\ref{tab:thermo} compare different values of $\lambda$ at the same ADM mass; this is not a variation with fixed coupling. If $\lambda$ itself is varied, an additional term $\mathcal K_\lambda\dd\lambda$ is required, where $\mathcal K_\lambda=(\partial M/\partial\lambda)_{S,Q,P,Q_d,\alpha}=c_6/(2r_h^5)+\OO(\lambda)$. Variation of $\alpha$ likewise requires its conjugate. These coupling variations are excluded from the fixed-coupling heat capacity used below.

With the ADM mass as energy, the fixed-charge Helmholtz potential is
\begin{equation}
 F_H=M-T_HS
 =\frac{r_h}{4}+\frac{3\A}{4r_h}+\frac{7\beta}{4r_h^5}
 +\OO(\lambda^2).
 \label{eq:helmholtz}
\end{equation}
This is not the grand-canonical potential at fixed electric potentials. A global finite-temperature ensemble in asymptotically flat space also requires boundary conditions for the thermal reservoir. In a cavity, for example, the local temperature and quasilocal energy replace their asymptotic counterparts~\cite{Lundgren2008}. The sign of Eq.~\eqref{eq:helmholtz} alone therefore does not establish global dominance over a thermal reference state.

The heat capacity at fixed charges and couplings is $C_{\rm ch}=(\partial M/\partial T_H)_{\rm ch}$. Differentiating along the horizon family gives
\begin{equation}
 \frac{\dd T_H}{\dd r_h}
 =\frac{1}{4\pi}\left(-\frac1{r_h^2}
 +\frac{3\A}{r_h^4}+\frac{35\beta}{r_h^8}\right)
 +\OO(\lambda^2).
 \label{eq:Tprime}
\end{equation}
The compact first-order heat-capacity expression is
\begin{equation}
 C_{\rm ch}\simeq
 2\pi r_h^2\frac{r_h^6-\A r_h^4-5\beta}
 {-r_h^6+3\A r_h^4+35\beta}.
 \label{eq:heatcapacity}
\end{equation}
Away from its poles, the strict expansion reads
\begin{equation}
 C_{\rm ch}=
 \frac{2\pi r_h^2(r_h^2-\A)}{3\A-r_h^2}
 +\frac{20\pi\beta(2\A-3r_h^2)}
 {r_h^2(3\A-r_h^2)^2}
 +\OO(\lambda^2).
 \label{eq:Cexpanded}
\end{equation}
For positive temperature, its sign tests local thermal response in the fixed-charge energy direction. The approximate pole satisfies $r_h^6-3\A r_h^4-35\beta=0$ when the numerator is nonzero. Higher orders matter near a pole, and a divergence alone does not establish a global phase transition or dynamical instability.

For numerical illustration we use the dimensionless parameters
\begin{equation}
 M=Q=1,\quad P=0.4,\quad Q_d=0.6,
 \quad\alpha=0.2,\quad\lambda=0.05.
 \label{eq:benchmark}
\end{equation}
Before setting $M=1$, the corresponding ratios are $Q/M$, $P/M$, $Q_d/M$, and $\lambda/M^2$. This gives $\A=0.41$, $c_6=-0.12096$, $\beta=-0.006048$, and $\epsilon_h\simeq0.063$. These are mathematical benchmarks, not parameters fitted to dark-matter or compact-object observations. The thermodynamic, orbital, and series tables retain the stated perturbative orders; Table~\ref{tab:optics} additionally reports unexpanded local characteristic speeds. Solving the displayed truncated lapse as an exact equation introduces differences of higher order. Both entries in Table~\ref{tab:thermo} have negative heat capacity. The first-order exterior criterion~\eqref{eq:ECbound} is comfortably satisfied, while the fast-mode causal limitation remains present.
\section{Neutral timelike geodesics}
\label{sec:timelike}

We consider structureless test particles with neither ordinary nor hidden gauge charge, neglecting radiation reaction and backreaction. Their specific energy and angular momentum are denoted by $E$ and $L$. This analysis concerns orbital stability in a fixed background; it does not replace a perturbation analysis of the Einstein--gauge fields.

The geodesic Lagrangian per unit rest mass is
\begin{equation}
 \mathcal L=\frac12\left[-f\dot t^{\,2}+\frac{\dot r^{\,2}}{f}
 +r^2\dot\theta^{\,2}+r^2\sin^2\theta\,\dot\phi^{\,2}\right],
 \label{eq:geodesicL}
\end{equation}
where a dot denotes proper-time differentiation. After varying the action, timelike normalization imposes $2\mathcal L=-1$. Spherical symmetry permits the equatorial choice $\theta=\pi/2$. The cyclic coordinates give $E=f\dot t$ and $L=r^2\dot\phi$, and the radial first integral is
\begin{equation}
 \dot r^{\,2}=E^2-V_{\rm eff}(r;L),
 \qquad
 V_{\rm eff}=f(r)\left(1+\frac{L^2}{r^2}\right).
 \label{eq:Veff}
\end{equation}
Together with $\dot t=E/f$ and $\dot\phi=L/r^2$, this specifies the equatorial motion. Differentiation at fixed $E,L$ gives $\ddot r=-V_{\rm eff}'/2$, or explicitly
\begin{equation}
\begin{split}
 \ddot r={}&-\frac{M}{r^2}+\frac{\A+L^2}{r^3}
 -\frac{3ML^2}{r^4}+\frac{2\A L^2}{r^5}\\
 &+\frac{3\beta}{r^7}+\frac{4\beta L^2}{r^9}+\OO(\lambda^2).
\end{split}
\label{eq:radialaccel}
\end{equation}
For $L\ne0$, the orbital shape can also be found from $u=1/r$ and differentiation with respect to $\phi$:
\begin{equation}
 \frac{\dd^2u}{\dd\phi^2}+u
 =\frac{M}{L^2}-\frac{\A u}{L^2}+3Mu^2-2\A u^3
 -\frac{3\beta u^5}{L^2}-4\beta u^7+\OO(\lambda^2).
 \label{eq:Binet}
\end{equation}

Circular orbits obey $V_{\rm eff}=E_c^2$ and $V_{\rm eff}'=0$. Defining
\begin{equation}
 D(r)=f-\frac{rf'}2
 =1-\frac{3M}{r}+\frac{2\A}{r^2}+\frac{4\beta}{r^6},
 \label{eq:Dcirc}
\end{equation}
the circular energy is
\begin{equation}
 E_c^2=\frac{f(r_c)^2}{D(r_c)}.
 \label{eq:Ecirc}
\end{equation}
The angular momentum of the same orbit is
\begin{equation}
 L_c^2=\frac{Mr_c-\A-3\beta/r_c^4}{D(r_c)}.
 \label{eq:Lcirc}
\end{equation}
An exterior moving timelike circular orbit requires $f>0$, $D>0$, and $f'>0$. A zero-angular-momentum static geodesic is a separate possibility if $f'=0$. These formulas recover the neutral RN expressions~\cite{Pugliese2011}. The outer zero of $D$ is the circular-null-geodesic boundary of the background metric. It is not automatically either of the NED optical photon rings.

The circular angular frequency referred to the asymptotic time coordinate is
\begin{equation}
 \Omega_\phi^2=\frac{f'(r_c)}{2r_c}
 =\frac{M}{r_c^3}-\frac{\A}{r_c^4}-\frac{3\beta}{r_c^8}.
 \label{eq:Omegaphi}
\end{equation}
A static local observer measures $v_c^2=r_cf'(r_c)/(2f(r_c))$, so $v_c<1$ is equivalent to $D>0$ on the moving circular branch.

Radial perturbations at fixed conserved quantities obey $\delta\ddot r+\omega_{r,\tau}^2\delta r=0$, with $\omega_{r,\tau}^2=V_{\rm eff}''/2$. A potential minimum is stable, a maximum is unstable, and $V_{\rm eff}''=0$ is marginal. Since $(\dot t_c)^2=1/D$, the radial epicyclic frequency in coordinate time is
\begin{equation}
 \Omega_r^2=D\omega_{r,\tau}^2
 =\frac12\left(ff''-2f'^2+\frac{3ff'}{r}\right)_{r_c}.
 \label{eq:Omegar}
\end{equation}
Spherical symmetry gives $\Omega_\theta=\Omega_\phi$, and therefore no rotation-induced nodal precession. For the proposed metric, Eq.~\eqref{eq:Omegar} becomes
\begin{equation}
\begin{split}
 \Omega_r^2={}&\frac{Mr_c^3-6M^2r_c^2+9M\A r_c-4\A^2}{r_c^6}\\
 &+\beta\frac{12r_c^2+Mr_c-12\A}{r_c^{10}}+\OO(\lambda^2).
\end{split}
\label{eq:Omegarexp}
\end{equation}

\begin{figure}[h]
\begin{center}
\includegraphics[width=0.4\textwidth]{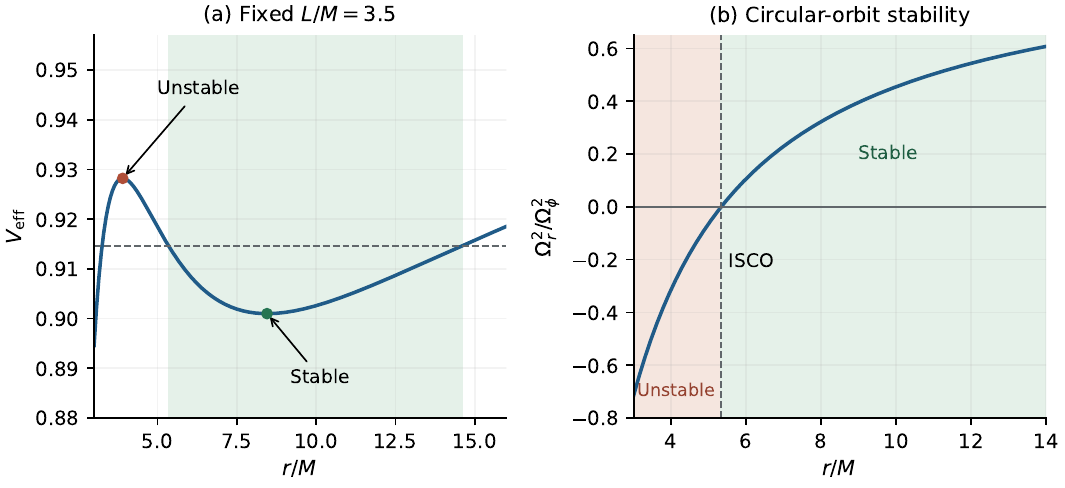}
\caption{Neutral timelike dynamics for the benchmark of Eq.~\eqref{eq:benchmark}. Left: effective potential at fixed $L/M=3.5$, with an unstable maximum and a stable minimum. The dashed line is the squared energy of the eccentric example; the shaded interval lies between its outer turning points. Right: the sign of $\Omega_r^2/\Omega_\phi^2$ along the family of circular orbits, with the ISCO at its zero. These plots use the displayed truncated lapse.}
\label{fig:timelike}	
\end{center}
\end{figure}

The ISCO is the marginally stable circular orbit on the exterior branch continuously connected to the RN ISCO. Its condition $\Omega_r^2=0$ gives
\begin{equation}
 r^4\big(Mr^3-6M^2r^2+9M\A r-4\A^2\big)
 +\beta(12r^2+Mr-12\A)=0.
 \label{eq:ISCOpoly}
\end{equation}
This polynomial must be supplemented by the exterior and timelike existence conditions. Let $r_0$ be the admissible exterior root of the RN cubic $Mr_0^3-6M^2r_0^2+9M\A r_0-4\A^2=0$. Then
\begin{equation}
 r_{\rm ISCO}=r_0-
 \beta\frac{12r_0^2+Mr_0-12\A}
 {r_0^4(3Mr_0^2-12M^2r_0+9M\A)}
 +\OO(\lambda^2).
 \label{eq:ISCOshift}
\end{equation}
For the nonextremal RN continuation used here, negative $\beta$ moves this orbit outward. The Schwarzschild limit gives $r_{\rm ISCO}=6M$. Additional roots at radii where Eq.~\eqref{eq:smallness} fails cannot be interpreted using the truncated lapse.
\begin{table}[htbp]
\centering
\caption{Neutral circular-orbit benchmarks. The nonlinear column is evaluated through first order in $\lambda$. The radius $r_\gamma^{(g)}$ refers to background null geodesics.}
\label{tab:orbits}

\renewcommand{\arraystretch}{1.15}
\setlength{\tabcolsep}{4pt}
\scriptsize

\resizebox{\columnwidth}{!}{%
\begin{tabular}{lrrr}
\hline
\toprule
Quantity & Schwarzschild & RN limit & Nonlinear branch \\
\midrule \hline
$r_\gamma^{(g)}/M$ & 3.000000 & 2.695826 & 2.696018 \\
$r_{\rm mb}/M$ & 4.000000 & 3.551558 & 3.551690 \\
$r_{\rm ISCO}/M$ & 6.000000 & 5.331548 & 5.331651 \\
$E_{\rm ISCO}$ & 0.9428090 & 0.9363460 & 0.9363467 \\
$L_{\rm ISCO}/M$ & 3.464102 & 3.249255 & 3.249266 \\
$M\Omega_{\rm ISCO}$ & 0.0680414 & 0.0780448 & 0.0780428 \\ \hline
\bottomrule
\end{tabular}%
}
\end{table}
Marginal binding is a distinct condition. Since rest at infinity corresponds to $E=1$, a marginally bound circular orbit obeys $E_c^2=1$, or $f^2-f+rf'/2=0$. Its first-order equation is
\begin{equation}
 r^4\big(Mr^3-4M^2r^2+4M\A r-\A^2\big)
 +2\beta(r^2+2Mr-\A)=0.
 \label{eq:MBO}
\end{equation}
It reduces to $r_{\rm mb}=4M$ for Schwarzschild. In the benchmark, $r_{\rm mb}\simeq3.551690M$ while $r_{\rm ISCO}\simeq5.331651M$. Between the outer background null circular orbit and the ISCO, circular timelike orbits are unstable; above the ISCO they are stable. The background null boundary is $r_\gamma^{(g)}\simeq2.696018M$.
The values in Table~\ref{tab:orbits} show that the nonlinear shifts in the neutral ISCO are small for this weak-coupling benchmark. The binding-energy fraction $1-E_{\rm ISCO}$ changes from approximately $0.06365397$ to $0.06365330$. This is an ideal geodesic binding estimate; a radiative accretion efficiency also depends on the disk and radiation model. At fixed $L/M=3.5$, the truncated metric has an unstable potential maximum at $r\simeq3.90262M$ and a stable minimum at $r\simeq8.45302M$, as illustrated in Fig.~\ref{fig:timelike}.

For eccentric motion, write $\mathcal R(r)=E^2-V_{\rm eff}(r;L)$. A nonplunging bound orbit requires two accessible outer turning points $r_p,r_a$ enclosing a potential well, with $\mathcal R>0$ between them. The asymptotic limit $V_{\rm eff}\to1$ makes $E<1$ necessary for bound motion, but it does not by itself exclude a plunge. Given the turning radii, the angular momentum is
\begin{equation}
 L^2=\frac{f(r_a)-f(r_p)}{f(r_p)/r_p^2-f(r_a)/r_a^2}.
 \label{eq:turningL}
\end{equation}
The energy then follows from $E^2=f(r_p)(1+L^2/r_p^2)$. The azimuth accumulated during one radial oscillation is
\begin{equation}
 \Delta\phi=2\int_{r_p}^{r_a}
 \frac{L\,\dd r}{r^2\sqrt{\mathcal R(r)}}.
 \label{eq:azimuthperiod}
\end{equation}
The corresponding coordinate-time radial period is
\begin{equation}
 T_r=2\int_{r_p}^{r_a}\frac{E\,\dd r}{f(r)\sqrt{\mathcal R(r)}}.
 \label{eq:radialperiod}
\end{equation}
Thus $\Omega_r=2\pi/T_r$, $\Omega_\phi=\Delta\phi/T_r$, and the periastron advance is $\Delta\varpi=\Delta\phi-2\pi$. In the small-eccentricity limit, this is $2\pi(\Omega_\phi/\Omega_r-1)$ with the circular epicyclic frequencies. Closed spatial orbits require a rational frequency ratio, as in the standard periodic-orbit classification~\cite{Levin2008}.

As an example in the truncated benchmark metric, $L/M=3.5$ and $E\simeq0.9563497$ give $r_p\simeq5.35084M$ and $r_a\simeq14.58621M$. The quadratures yield $T_r\simeq324.809M$, $\Delta\phi\simeq11.56037$ radians, and $\Delta\varpi\simeq5.27718$ radians. The radial and azimuthal frequencies are approximately $M\Omega_r=0.0193442$ and $M\Omega_\phi=0.0355912$.

The bound-orbit separatrix is obtained when the pericentre becomes a double root associated with an unstable circular orbit: $\mathcal R(r_u)=\mathcal R'(r_u)=0$. The radial period grows without bound as a generic bound orbit approaches this homoclinic boundary, producing whirling motion near $r_u$ \cite{Levin2008}. Eccentric bound orbits may have pericentres below the ISCO, which limits stable circular motion. For an incoming particle at a specified unbound energy, the capture threshold can similarly be found from the unstable circular solution $E^2=E_c^2(r_u)$ and $L_{\rm crit}^2=L_c^2(r_u)$.

These results are specific to neutral probes. An electrically charged or hidden-charged particle requires the appropriate potential term in its Lagrangian and the corresponding Lorentz force. In particular, ordinary electric charge interacting with the magnetic monopole generally changes the planar-orbit construction.
\section{Conclusion}

The quartic visible--hidden gauge interaction produces a controlled inverse-sixth-power deformation of the RN exterior, with small increases in the marginally bound and ISCO radii for the benchmark. Its horizon, energy-condition, thermodynamic, and neutral-orbit properties follow consistently from the same radial branch, and the fixed-charge first law holds both perturbatively and as an exact radial identity. The unexpanded characteristic equation confirms that the isolated cross interaction has a mixed mode outside the background light cone; this is not removed by improving the coupling expansion. Energy conditions and Lorentzian optical metrics therefore do not make the benchmark a causally acceptable photon model under the background-cone criterion. Additional interactions or a specified microscopic completion are needed to reassess that limitation. The exterior expansion does not determine the central geometry or establish dynamical stability.

\section*{Data availability}
No data was used for the research described in the article.
\appendix
\section{Metric expansion through sixth order}
\label{app:series}

The nonlinear electric fields inside Eq.~\eqref{eq:integral} can be expanded to higher order without guessing the density. Define $s=\lambda/r^4$, $e(s)=r^2E(r)$, and $d(s)=r^2\Ed(r)$. Write $e(s)=\sum_{n\ge0}e_ns^n$ and $d(s)=\sum_{n\ge0}d_ns^n$, with $e_0=Q$ and $d_0=Q_d$. For $n\ge1$, introduce the finite convolutions
\begin{equation}
 U_{n-1}=\sum_{i+j+k=n-1}e_i d_j d_k,
 \label{eq:convolutions}
\end{equation}
\begin{equation}
 W_{n-1}=\sum_{i+j+k=n-1}e_i e_j d_k-P^2d_{n-1}.
 \end{equation}
Expanding the two flux equations gives the recursive linear system
\begin{equation}
 \begin{pmatrix}e_n\\d_n\end{pmatrix}
 =-\frac8\kappa
 \begin{pmatrix}1&-a\\-a&1\end{pmatrix}
 \begin{pmatrix}U_{n-1}\\W_{n-1}\end{pmatrix}.
 \label{eq:fieldrecurrence}
\end{equation}
Let $H(s)=r^4\rho(r)=\sum_{n\ge0}h_ns^n$. Equation~\eqref{eq:rhoexact} gives
\begin{equation}
 H=\frac{e^2+d^2+2aed+P^2}{4}
 +s(6e^2d^2-2P^2d^2).
 \label{eq:Hseries}
\end{equation}
At fixed flux constants, the electric Legendre transform implies $H'(s)=2(P^2-e^2)d^2$. Consequently $h_0=\A$ and, for $n\ge1$,
\begin{equation}
 h_n=\frac2n\left[
 P^2\sum_{j+k=n-1}d_jd_k
 -\sum_{i+j+k+\ell=n-1}e_ie_jd_kd_\ell\right].
 \label{eq:hn}
\end{equation}
Termwise integration of Eq.~\eqref{eq:integral} gives $c_{4n+2}=h_n/(4n+1)$. The metric series through sixth order is
\begin{equation}
\begin{split}
 f(r)={}&1-\frac{2M}{r}+\frac{\A}{r^2}
 +\frac{\lambda c_6}{r^6}+\frac{\lambda^2c_{10}}{r^{10}}
 +\frac{\lambda^3c_{14}}{r^{14}}\\
 &+\frac{\lambda^4c_{18}}{r^{18}}
 +\frac{\lambda^5c_{22}}{r^{22}}
 +\frac{\lambda^6c_{26}}{r^{26}}+\OO(\lambda^7).
\end{split}
\label{eq:series6}
\end{equation}
Equations~\eqref{eq:fieldrecurrence} and~\eqref{eq:hn}, with $1\le n\le6$, are finite algebraic definitions of every coefficient in this expression. They avoid printing large charge polynomials. The first coefficient is Eq.~\eqref{eq:lapse}; the next one is explicitly
\begin{equation}
 c_{10}=\frac{16Q_d^2}{9\kappa}
 \left[(Q^2-P^2)^2+Q^2Q_d^2-2aQQ_d(Q^2-P^2)\right].
 \label{eq:c10}
\end{equation}
The accompanying script evaluates the recurrences using exact rational arithmetic for the benchmark before converting to decimals; the results are in Table~\ref{tab:series}. In geometric units $[c_{4n+2}]={\rm length}^{2n+2}$, so each term $\lambda^nc_{4n+2}/r^{4n+2}$ is dimensionless. Higher powers of $\lambda$ must not be confused with a regular expansion valid at the origin.
\begin{table}[htbp]
\centering
\caption{Metric-series coefficients through sixth order in $\lambda$ for the benchmark charge amplitudes. The expansion and dimensional conventions are given in Appendix~\ref{app:series}.}
\label{tab:series}

\renewcommand{\arraystretch}{1.05}
\setlength{\tabcolsep}{3pt}
\fontsize{5}{6}\selectfont

\begin{tabular*}{\columnwidth}{@{\extracolsep{\fill}}|c|c|c|}
\hline
Order $n$ & Coefficient & Numerical value \\
\hline
1 & $c_{6}$  & -0.12096 \\
\hline
2 & $c_{10}$ & 0.6237090909 \\
\hline
3 & $c_{14}$ & -5.688383146 \\
\hline
4 & $c_{18}$ & 69.78932029 \\
\hline
5 & $c_{22}$ & -1018.985126 \\
\hline
6 & $c_{26}$ & 16709.00738 \\
\hline
\end{tabular*}

\end{table}
\section{Principal symbol of the mixed gauge modes}
\label{app:principal}

The factorization used in Sec.~\ref{sec:optics} follows directly from the linearized gauge equations. Define $A_e=1+8\lambda\Ed^2$, $C_e=1+8\lambda(E^2-b^2)$, and $D_e=A_eC_e-a^2$. For a wave covector $k_\mu$, put $U^\nu=k_\mu F^{\mu\nu}$ and $V^\nu=k_\mu B^{\mu\nu}$. In transverse gauge, the visible principal equation for potential amplitudes $\xi^\mu,\zeta^\mu$ is
\begin{equation}
 A_e k^2\xi^\nu+a k^2\zeta^\nu
 -16\lambda U^\nu(V\cdot\zeta)=0.
 \label{eq:principalF}
\end{equation}
The hidden equation is
\begin{equation}
 C_e k^2\zeta^\nu+a k^2\xi^\nu
 -16\lambda V^\nu(U\cdot\xi)=0.
 \label{eq:principalB}
\end{equation}
In a local orthonormal frame, take propagation perpendicular to the radial direction and eliminate the longitudinal constraints. With $\sigma=\omega^2-k_\perp^2$, $\chi=16\lambda E\Ed$, and $\zeta_m=16\lambda b\Ed$, one polarization convention gives the four-dimensional transverse principal matrix
\begin{equation}
 \mathsf P=\begin{pmatrix}
 A_e\sigma&0&a\sigma&-\zeta_m\omega k_\perp\\
 0&A_e\sigma&0&a\sigma+\chi\omega^2\\
 a\sigma&0&C_e\sigma&0\\
 -\zeta_m\omega k_\perp&a\sigma+\chi\omega^2&0&C_e\sigma
 \end{pmatrix}.
 \label{eq:principalMatrix}
\end{equation}
Its determinant factors as
\begin{equation}
 \det\mathsf P=\sigma^2\left[
 D_eA_eC_e\sigma^2-D_e(a\sigma+\chi\omega^2)^2
 -A_eC_e\zeta_m^2\omega^2k_\perp^2\right].
 \label{eq:principalDet}
\end{equation}
The factor $\sigma^2$ represents the two ordinary physical polarizations. Writing $\Gamma=\omega^2/k_\perp^2$, the mixed pair satisfies $\mathcal P(\Gamma)=0$, where the exact local quadratic is
\begin{equation}
\begin{split}
 \mathcal P(\Gamma)={}&D_e(D_e-2a\chi-\chi^2)\Gamma^2\\
 &\quad-\big[2D_e(D_e-a\chi)+A_eC_e\zeta_m^2\big]\Gamma
 +D_e^2.
\end{split}
\label{eq:Gammaexact}
\end{equation}
The coefficient of $\Gamma^2$ is $D_e[A_eC_e-(a+\chi)^2]$. Substitution of $\Gamma=1$ gives Eq.~\eqref{eq:exactConeBracket} directly, providing an exact test of the fast mode without a weak-coupling expansion. Numerically, we solve Eqs.~\eqref{eq:fluxF} and~\eqref{eq:fluxB} for the dimensionless amplitudes $r^2E,r^2\Ed$ and then solve this quadratic. At a specified areal radius its coefficients are independent of the unknown higher-order lapse, so the unexpanded local speeds in Table~\ref{tab:optics} do not require a perturbative background metric. The accompanying script checks the algebraic residuals and the root-bracketing inequalities throughout the sampled exterior.

The radial background field is invariant under local boosts in the time--radial plane. Restoring a radial wave number therefore replaces $\omega^2$ in the cone equation by $\omega^2-k_{\hat r}^2$. Expanding the two roots about the Coulomb branch gives Eq.~\eqref{eq:Gammas}. The derivation assumes the constitutive coefficients remain nondegenerate; it establishes the local characteristic structure, not a global well-posedness or nonlinear-stability theorem.
\acknowledgments
 This work is Supported by the National Natural Science Foundation of China (Grant No. 12247101), the Fundamental Research Funds for the Central Universities (Grant No. lzujbky-2025-jdzx07), the Natural Science Foundation of Gansu Province (No.25JRRA799), and the '111 Center' under Grant No. B20063.

\end{document}